\documentclass[a4paper,12pt]{article}
\usepackage{float}
\usepackage{tabularx}
\usepackage{algorithm}
\usepackage{amsmath,amssymb}
\usepackage{bm}
\usepackage{centernot}
\usepackage{algpseudocode}
\usepackage{graphicx}
\usepackage{amsmath}
\usepackage{amssymb}
\usepackage{pifont}
\usepackage{amsmath}
\usepackage{amsfonts}
\usepackage{cite}
\usepackage{adjustbox}
\usepackage{multirow}
\usepackage{color}
\usepackage{longtable}
\usepackage{pdflscape}
\usepackage{rotating}
\usepackage{xcolor}

\usepackage{xcolor}
\usepackage[colorlinks = true,
            linkcolor = blue,
            urlcolor  = blue,
            citecolor = blue,
            anchorcolor = blue]{hyperref}
\usepackage[margin=0.5in,footskip=0.25in]{geometry}
\title{Combinatorial Data Analysis and Genetic Algorithm-Based
Reconstruction of Near-Isospectral Potentials for
Neutron--Deuteron Scattering}          
\author{Anil Khachi$^{1}$, Shikha Awasthi$^{2}$ \& Tarachand Verma$^{3}$ \\\\
$^{1}$Department of Applied Sciences, School of Engineering and Technology\\CGC University, Mohali, Punjab, 140307, India\\ 
\\
$^{2}$Department of Physics and Astronomical Sciences,\\ Central University of Himachal Pradesh Dharamshala, 176215, \\Himachal Pradesh, Bharat, India\\
\\
$^{3}$Department of Computer Science, School of Computer Science \& Engineering\\ Galgotias University, Uttar Pradesh, India.\\
}

\begin{document}

\maketitle

\begin{abstract}
A Combinatorial Data Analysis (CDA) and Genetic Algorithm (GA)-based framework for the inverse reconstruction of near-isospectral
potentials is presented and applied to the ${}^{2}S_{1/2}$ doublet
channel of neutron--deuteron ($nd$) scattering. The interaction is
modeled using a Morse-type potential within an effective two-body
description. The reconstruction is performed using two complementary approaches: CDA, a deterministic parameter-screening method, and GA-based optimization with physically motivated parameter constraints. Benchmark phase shifts reported by Huber
\textit{et al.} over a laboratory energy range of
$1$--$19~\mathrm{MeV}$ are used to determine the admissible potential parameters. CDA identifies a family of potential parameter sets that reproduce the benchmark phase shifts within the adopted numerical tolerance, demonstrating the non-uniqueness of the inverse reconstruction. The independently obtained GA solution provides a comparable description of the benchmark data and is consistent with the CDA-based reconstruction. The corresponding bound-state energies calculated using the matrix method are $-6.25698~\mathrm{MeV}$ (Analytically) and $-5.491~\mathrm{MeV}$ (Numerically) for the CDA potential; and $-6.25701~\mathrm{MeV}$ (Analytically) and $-5.394~\mathrm{MeV}$ (Numerically) for the GA potential. In addition, the radial dependence of the phase shift, amplitude
function, and wave function is investigated for neutron--deuteron
scattering, providing a complementary view of the scattering
solutions obtained from the effective interaction. The low-energy scattering behavior is further investigated using
the modified effective-range approximation (ERA) proposed by
Fukukawa \textit{et al.}, from which the scattering length,
effective range, and additional parameter $q_Q$ are extracted
by fitting the given low-energy scattering phase shifts in the
${}^{2}S_{1/2}$ channel. Overall, the combined CDA, GA, and modified ERA analyses provide a computational framework for investigating effective-potential reconstruction, its non-uniqueness, and the low-energy behavior of neutron--deuteron scattering. The methodology may be extended to other scattering systems and potential forms, subject to system-specific validation.

\end{abstract}
keywords:{Scattering phase shifts, combinatorial data analysis, genetic algorithm, matrix method, Near-isospectral potentials, $nd$ system, binding energy.}

\section{Introduction}
\label{section1}

\noindent
Investigating nuclear interactions is a major focus of nuclear
physics, providing insights into the structural properties of light
nuclei and the forces governing their interactions. The analysis of
particle-scattering observables offers important information about
nuclear interactions and their role in nuclear stability. Many
researchers have investigated the scattering of nucleons by light
nuclei to understand the underlying interactions~\cite{Aaron, Amado, Vallieres, Lim}. Nucleon--deuteron ($nd$) scattering provides an important testing ground for studying few-nucleon dynamics. Although the system consists of only three nucleons, its theoretical description is challenging because the interaction involves genuine three-body dynamics~\cite{Kuros}.

\noindent
The $nd$ system has been investigated extensively by several research groups, including the Lisbon group~\cite{Lisbon}, the Pisa
group~\cite{Pisa}, the Cracow group~\cite{Cracow}, and the Durham
group~\cite{Durham}. Researchers including Chen, Kuros, Kievsky,
Ishikawa, and Huber have studied nucleon--deuteron interactions using three-body theoretical approaches. Chen~\cite{Chen} (1985) calculated Faddeev eigenvalues and variational bounds for the neutron--deuteron bound state using four different potential models. Kuros~\cite{Kuros} (1997) formulated three-nucleon scattering using an effective nucleon--deuteron interaction, referred to as an optical potential. Kievsky~\cite{Kievsky} (1998) applied the complex Kohn variational principle and the hyperspherical harmonics technique to investigate $nd$ scattering above the deuteron breakup threshold.

\noindent
In 2003, Ishikawa~\cite{Ishikawa} solved modified Faddeev equations
using several realistic nucleon--nucleon ($NN$) potentials to study
the three-nucleon bound state. For elastic $nd$ scattering, Huber
and Golak~\cite{Huber} performed a phase-shift analysis using the
Faddeev formalism and the Bonn-B $NN$ potential. Their calculated
phase shifts and associated scattering parameters provide benchmark
data for comparisons with other theoretical approaches
~\cite{Khirali}. More recently, the Laha group
~\cite{Khirali,MR2} investigated $nd$ scattering using the
Manning--Rosen potential~\cite{MR} and the Phase Function Method
(PFM)~\cite{Calogero,Babikov}. These studies demonstrate the
importance of both microscopic three-body calculations and
effective-potential approaches in describing nucleon--deuteron
scattering.

\noindent
Our group~\cite{Res1,Comp} introduced an algorithm for calculating scattering phase shifts using the reference-potential approach proposed by M.~Selg~\cite{Selg,Selg2}. We have also investigated nucleon--nucleon and nucleon--nucleus scattering using the phase equation, Morse-type potentials, and numerical integration methods~\cite{pp,Anil,IJP}. In addition, our previous studies examined nucleon--deuteron scattering using Morse-type interactions and Runge--Kutta integration~\cite{PAN,Astro}. The PFM provides a convenient formulation for calculating scattering phase shifts directly from the interaction potential by integrating the phase equation, without requiring the scattering wave function as the primary numerical unknown. However, the use of the PFM and a particular potential form alone does not establish the uniqueness of the reconstructed interaction. Different parameter combinations may reproduce the same scattering data with comparable accuracy,
making the inverse reconstruction problem an important subject of
investigation.

\noindent
The present work extends our previous studies by focusing on the inverse reconstruction and non-uniqueness of effective interaction potentials for the ${}^{2}S_{1/2}$ doublet channel of neutron--deuteron ($nd$) scattering. A Morse-type potential is employed within an effective two-body description, and the benchmark phase shifts reported by Huber \textit{et al.}~\cite{Huber} over the laboratory energy range of $1$--$19~\mathrm{MeV}$ are used for the reconstruction.
The principal methodological contribution is the combined use of
Combinatorial Data Analysis (CDA) and Genetic Algorithm (GA)
optimization. CDA identifies a family of admissible potential
parameter sets that reproduce the benchmark phase shifts within
the adopted numerical tolerance, while GA provides an independent
optimization-based assessment of the reconstructed solutions.
This approach enables the parameter variability and consistency
of alternative reconstructions to be examined, rather than relying
solely on a single best-fit potential. The term
``near-isospectral potentials'' is used here to describe potentials
whose calculated phase shifts agree with the reference data within
the specified numerical tolerance; it does not imply exact
isospectrality or uniqueness of the underlying interaction. Furthermore, the radial evolution of the phase shift, amplitude
function, and wave function is examined for the
${}^{2}S_{1/2}$ channel, extending the analysis beyond phase-shift
reproduction to the radial characteristics of the scattering
solutions.
\noindent The low-energy scattering behavior is further investigated using the modified effective-range approximation (ERA) proposed by Fukukawa \textit{et al.}~\cite{Fukukawa}. The scattering length $a_{nd}$, effective range $r_{nd}$, and additional parameter $q_Q$ are extracted by fitting the modified ERA to the supplied low-energy phase shifts.
This analysis complements the potential reconstruction by
characterizing the low-energy effective-range function in the
${}^{2}S_{1/2}$ channel.

\noindent The present study adopts a phenomenological effective two-body description and does not aim to provide a microscopic derivation of the neutron--deuteron ($nd$) interaction or to replace rigorous three-body calculations based on realistic nucleon--nucleon ($NN$) and three-nucleon forces. Instead, it investigates the reconstruction of effective Morse-type potentials from benchmark scattering phase shifts using complementary Combinatorial Data Analysis (CDA) and Genetic Algorithm (GA) approaches. By identifying a family of potentials that reproduce the benchmark data with comparable accuracy, the study quantitatively illustrates the non-uniqueness of inverse-potential reconstruction within the adopted potential form and energy range.
The calculated bound-state energy is considered an additional
property of the effective interaction. This computational framework may be extended to other scattering systems, partial waves, and potential forms, provided
suitable scattering data are available. Such extensions, together
with comparisons against additional observables and microscopic
calculations, would help assess the robustness and physical
applicability of the reconstructed interactions.

\noindent The remainder of this paper is organized as follows. Section~\textbf{2} describes the theoretical and computational methodology. Section~\textbf{3} presents and discusses the results, and Section~\textbf{4} summarizes the
main conclusions.

\section{Theoretical Framework}

\subsection{Reference Potential Approach}

\noindent The present analysis is carried out within the framework of the Reference Potential Approach (RPA), combined with the Phase Function Method (PFM). In this approach, the Morse potential is employed as an effective reference interaction for the neutron--deuteron ($nd$) system~\cite{Selg2}. It is expressed as
\begin{equation}
V_M(r)=V_0\left[
e^{-2(r-r_m)/a_m}
-2e^{-(r-r_m)/a_m}
\right],
\label{eq1}
\end{equation}
\noindent where $V_0$ denotes the depth of the potential well, $r_m$ represents the equilibrium distance corresponding
to maximum attraction, and $a_m$ controls the range and shape of the potential.

\noindent In the present calculations, the analytical bound-state energy relation for the Morse potential is used to determine the potential depth $V_0$ in terms of the range parameter $a_m$ and a prescribed binding energy. For the conventional analytical Morse solution, the ground-state energy is given by
\begin{equation}
E_0
=-\frac{\hbar^2}{2\mu a_m^2}
\left(\lambda-\frac{1}{2}\right)^2,
\label{eq:morse_energy}
\end{equation}
where
\begin{equation}
\lambda=\sqrt{\frac{2\mu V_0a_m^2}{\hbar^2}},
\label{eq:morse_lambda}
\end{equation}
and $\mu$ is the reduced mass of the neutron--deuteron system. The potential depth is determined using the analytical Morse energy relation by setting the prescribed bound-state energy ($E_0)~\mathrm{MeV}$. Accordingly,
\begin{equation}
V_0=\frac{\hbar^2}{2\mu_{nd}a_m^2}
\left(
\frac{1}{2}+\sqrt{\frac{2\mu_{nd}E_0~a_m^2}{\hbar^2}}\,
\right)^2.
\label{eq:morse_depth}
\end{equation}
\noindent This analytical condition is incorporated into both the Combinatorial Data Analysis (CDA) and Genetic Algorithm (GA) procedures, constraining the analytical Morse energy to the prescribed value during parameter optimization. For each set of potential parameters, the resulting value of $V_0$ is substituted into the Morse potential given in Eq.~\eqref{eq1}. The resulting interaction is then used in the Phase Function Method (PFM) to calculate the scattering phase shifts (SPS), radial wave functions, and amplitude functions for the neutron--deuteron ($nd$) system. The numerical bound-state energy obtained by solving the radial Schr\"odinger equation is evaluated separately, as it may differ from the prescribed analytical Morse energy.


\subsection{General Theory: Schr\"odinger Equation}

\noindent The non-relativistic description of elastic $nd$ scattering is based on the radial Schr\"odinger equation for the relative motion of the neutron and deuteron. For a particle with reduced mass $\mu_{nd}$ moving in an interaction potential $V(r)$, the radial equation for orbital angular momentum $\ell$ is
\begin{equation}
-\frac{\hbar^2}{2\mu_{nd}}
\left[
\frac{d^2}{dr^2}
+k_{\rm c.m.}^2
-\frac{\ell(\ell+1)}{r^2}
\right]u_\ell(k_{\rm c.m.},r)
=V(r)u_\ell(k_{\rm c.m.},r),
\label{SE}
\end{equation}
where $u_\ell(k_{\rm c.m.},r)$ is the reduced radial wave function and $k_{\rm c.m.}$ is the center-of-mass scattering wave number, defined as
\begin{equation}
k_{\rm c.m.}=\sqrt{\frac{2\mu E_{\rm c.m.}}{\hbar^2}},
\label{kcm}
\end{equation}
where, $\hbar^2/2\mu = 31.10138~\text{MeV fm}^2$, 
and $\mu = 625.98746~\text{MeV}/c^2$. 
$\ell$ indicates the orbital quantum number, $V(r)$ is the pair interaction potential and the energy of projectile $E_{lab}$ is converted into center of mass energy $E_{c.m.}$ for non-relativistic kinematics as 
$E_{c.m}=\frac{M_d}{M_n+M_d}E_{lab}$. where $M_n$ and $M_d$ are the masses of the incident neutron and the deuteron target, respectively.

\noindent Assuming that the potential has a limited range, and knowing that the homogeneous equation:

\begin{equation}
\frac{\hbar^2}{2\mu} \bigg[\frac{d^2}{dr^2}+\big(k^2-\ell(\ell+1)/r^2\big)\bigg]u'_{\ell}(k,r)=0
\end{equation}

has regular and irregular solutions in the form of Riccati--Bessel functions of the first and second kind, respectively:

\begin{equation}
\hat{j}_\ell(k r)=k r \, j_\ell(k r) \xrightarrow[r \to \infty]{} \sin \left(k r-\frac{\ell \pi}{2}\right)
\end{equation}

\begin{equation} 
\hat{n}_\ell(k r)=k r \, \eta_\ell(k r) \xrightarrow[r \to \infty]{} -\cos \left(k r-\frac{\ell \pi}{2}\right)
\end{equation} 

It can be shown that the asymptotic expression for the radial part of the wave function Eq.~(\ref{SE}) can be written as:

\begin{equation}
u_\ell(r) \xrightarrow[r \to \infty]{} A_\ell \sin \left(k r-\frac{\ell \pi}{2}+\delta_\ell\right)
\label{uell}
\end{equation} 

where $A_\ell$ is the amplitude of the wave function and $\delta_\ell$ is the phase shift for orbital angular quantum number $\ell$. It can be obtained by comparing the numerical solution of Eq.~(\ref{SE}) for large radii with Eq.~(\ref{uell}).
\subsection{Variable Phase Approach (VPA)}  
\noindent The Variable Phase Approach (VPA) \cite{Calogero,Babikov} transforms the Schr$\ddot{\text{o}}$dinger equation for the wave function into a differential equation (generalised Riccati type) for the phase shift, offering a more direct computational approach. To achieve this, the wave function can be taken as a linear combination of Riccati-Bessel functions:
\begin{equation}
u_\ell(r)=C_1(r) \hat{j}_\ell(k r)+C_2(r) \hat{n}_\ell(k r)    
\end{equation}
\noindent where \(\tilde{j}_\ell(k r)\) and \(\tilde{n}_\ell(k r)\) are the regular and irregular Riccati-Bessel functions, respectively. Applying the variable coefficient method to this expression leads to the condition:
\begin{equation}
    \hat{j}_\ell(k r) \frac{C_1(r)}{d r}+\hat{n}_\ell(k r) \frac{C_2(r)}{d r}=0
\end{equation}
And making use of the Wronskian connecting the Riccati-Bessel functions
\begin{equation}
W(r)=
\hat{j}_{\ell}(kr)\frac{d\hat{n}_{\ell}(kr)}{dr}
-\hat{n}_{\ell}(kr)\frac{d\hat{j}_{\ell}(kr)}{dr}
=k.
\end{equation}
one can transform second-order differential equation Eq.(\ref{SE}) to first-order non-homogeneous differential equation of Riccati type \cite{Calogero,Babikov} given by
\begin{equation}
\delta_{\ell}'(k,r)=-\frac{V(r)}{{k\left(\hbar^{2} / 2 \mu\right)}}\bigg[\cos(\delta_\ell(k,r))\hat{j}_{\ell}(kr)-\sin(\delta_\ell(k,r))\hat{\eta}_{\ell}(kr)\bigg]^2
\label{PFMeqn}
\end{equation}
 
\noindent Here Prime denotes differentiation of phase function with respect to distance. Eq.~(\ref{PFMeqn}) will be used as our main tool for studying the properties of scattering phase shifts for $nd$ system. The advantage of the variable phase approach is that using the well-known traditional approaches, one integrates the radial Schr$\ddot{\text{o}}$dinger equation from the origin to the asymptotic region where the potential $V(r)$ is negligible and then compares the phase of the radial wave function with that of a free wave and thus obtain the phase shift. In the variable phase approach, we need only integrate a first-order nonlinear differential equation from the origin to the asymptotic region, thereby obtaining directly the value of the scattering phase shift. In integral form, the VPA equation or ``phase equation," can be written as
\begin{equation}
\delta(k,r)=-\frac{1}{{k\left(\hbar^{2} / 2 \mu\right)}}\int_{0}^{r}{V(r)}\bigg[\cos(\delta_{\ell}(k,r))\hat{j_{\ell}}(kr)-\sin(\delta_{\ell}(k,r))\hat{\eta_{\ell}}(kr)\bigg]^2 dr
\end{equation}

\noindent Eq.~(\ref{PFMeqn}) is numerically solved using Runge-Kutta 5$^{th}$ order (RK-5) method \cite{Butcher} subjected to the boundary condition $\delta_{\ell}(0) = 0$.The above equation can be used to evaluate the phase function $\delta(r)$, which defines the total phase shift up to r. Then the desired phase shift of interest (solution of a non-linear differential equation) is the limiting value
\begin{equation}
    \delta=\lim_{r \to \infty} \delta_\ell(r)
\end{equation}
\noindent $\delta$ suffers no mod $\pi$
ambiguity. To calculate $\delta$ the phase function $\delta(k,r)$ is evaluated up to a cut-off point at which $\delta(k,r)$ saturates or stabilizes. The function $\delta_{\ell}(r)$ does have a limit as ${r \to \infty}$ and that limit is the desired extracted phase shift. The physical implication of the cut-off point is that it is the radial distance beyond which the inter-nuclear potential can be considered zero. For $\ell = 0$, the Riccati-Bessel and Riccati-Neumann functions $\hat{j}_0$ and $\hat{\eta}_0$ get simplified as $\sin(kr)$ and $-\cos(kr)$, so Eq~(\ref{PFMeqn}), for $\ell = 0$ becomes 
\begin{equation}
\delta'_0(k,r)=-\frac{V(r)}{{k\left(\hbar^{2} / 2 \mu\right)}}\sin^2[kr+\delta_0(k,r)]
\end{equation}
\noindent In the above equation, the function $\delta_0(k,r)$ was termed ``Phase function'' by Morse and Allis \cite{Morse}. Because the nucleon-nucleon interactions are short-range, we integrate our phase shift equations to a distance of about 5~fm where the \textit{nd} potential becomes very weak.
\subsubsection{Generation of Energy and SPS Combinations}

\noindent Given the reference scattering phase shifts (SPS) and the corresponding energy values, we generate all possible combinations of these data points. This results in \( \binom{n}{r} \) combinations, where \( n \) represents the total number of SPS data points and \( r \) represents the number of model parameters. Specifically, we focus on generating combinations of energy values (Table \ref{nd}) and their corresponding scattering phase shifts (SPS) to explore the parameter space of the Morse potential model.


\section{Optimization Procedure}

The objective of the present work is to identify a physically admissible family of interaction potentials that simultaneously reproduces:
\begin{enumerate}
    \item The benchmark scattering phase shifts $\delta(E,r)$,
    \item The Ground state Binding energy (by both Analytical and Numerical solutions)
    \item Wavefunctions for $E < 0$ and $E > 0$, and
    \item The low-energy scattering parameters using modified effective-range approximation (ERA).
\end{enumerate}

\noindent To achieve this, we employ a Genetic Algorithm (GA), a population-based metaheuristic optimization technique that efficiently explores the parameter space while reducing the likelihood of convergence to local minima \cite{AnilPRC}. The GA employs evolutionary operators, including selection, crossover, and mutation, to search for near-optimal parameter sets that provide the best agreement with the reference phase-shift data.

\noindent To quantify the agreement between the simulated scattering phase shifts (SPS) and the reference SPS, we minimize the Mean Absolute Error (MAE), which serves as the cost function. The MAE is defined as:
\begin{equation}
\mathrm{MAE} = \frac{1}{N}\sum_{i=1}^{N}
\left|\delta_i^{\mathrm{sim}}-\delta_i^{\mathrm{exp}}\right|
\label{MAE}
\end{equation}
where \( \delta_{\text{sim}} \) and \( \delta_{\text{exp}} \) represent the simulated and reference phase shifts, respectively.
\noindent This minimization procedure is carried out over different combinations of energy values and their corresponding SPS, resulting in \( \binom{n}{r} \) sets of model parameters, each associated with a corresponding MAE value.


\subsection{Genetic Algorithm}

\noindent To determine the optimal interaction potential parameters, a Genetic Algorithm (GA) is employed. The GA is a population-based metaheuristic optimization technique widely used for parameter estimation and data-driven modeling because of its ability to efficiently explore complex, multi-dimensional parameter spaces \cite{Arushi}. In the present work, the GA is used as an independent optimization method to determine the potential parameters that minimize the discrepancy between the calculated and reference scattering phase shifts while satisfying the prescribed physical constraints.

\noindent The optimization begins with the generation of an initial parent population within predefined parameter bounds. Each individual in the population represents a possible set of Morse potential parameters. The quality of each candidate solution is evaluated using the Mean Absolute Error (MAE), which serves as the objective (cost) function.

\noindent Genetic algorithms offer several advantages, including population-based exploration, iterative refinement of solutions, and reduced sensitivity to local minima. These characteristics make them particularly suitable for multidimensional optimization problems involving discrete, continuous, or mixed parameter spaces.

\noindent A key advantage of the Genetic Algorithm (GA) is its ability to efficiently perform global optimization by exploring the parameter space through stochastic evolutionary operators acting on a population of candidate solutions over successive generations. Compared with conventional local optimization methods, the GA is less susceptible to becoming trapped in local minima, thereby increasing the likelihood of identifying near-optimal parameter sets. The optimization workflow is summarized as:
\[
\mathbf{Population}
\rightarrow
\mathbf{Selection}
\rightarrow
\mathbf{Crossover}
\rightarrow
\mathbf{Mutation}
\]

\begin{figure}[!htbp]
\centering
\includegraphics[scale=0.15]{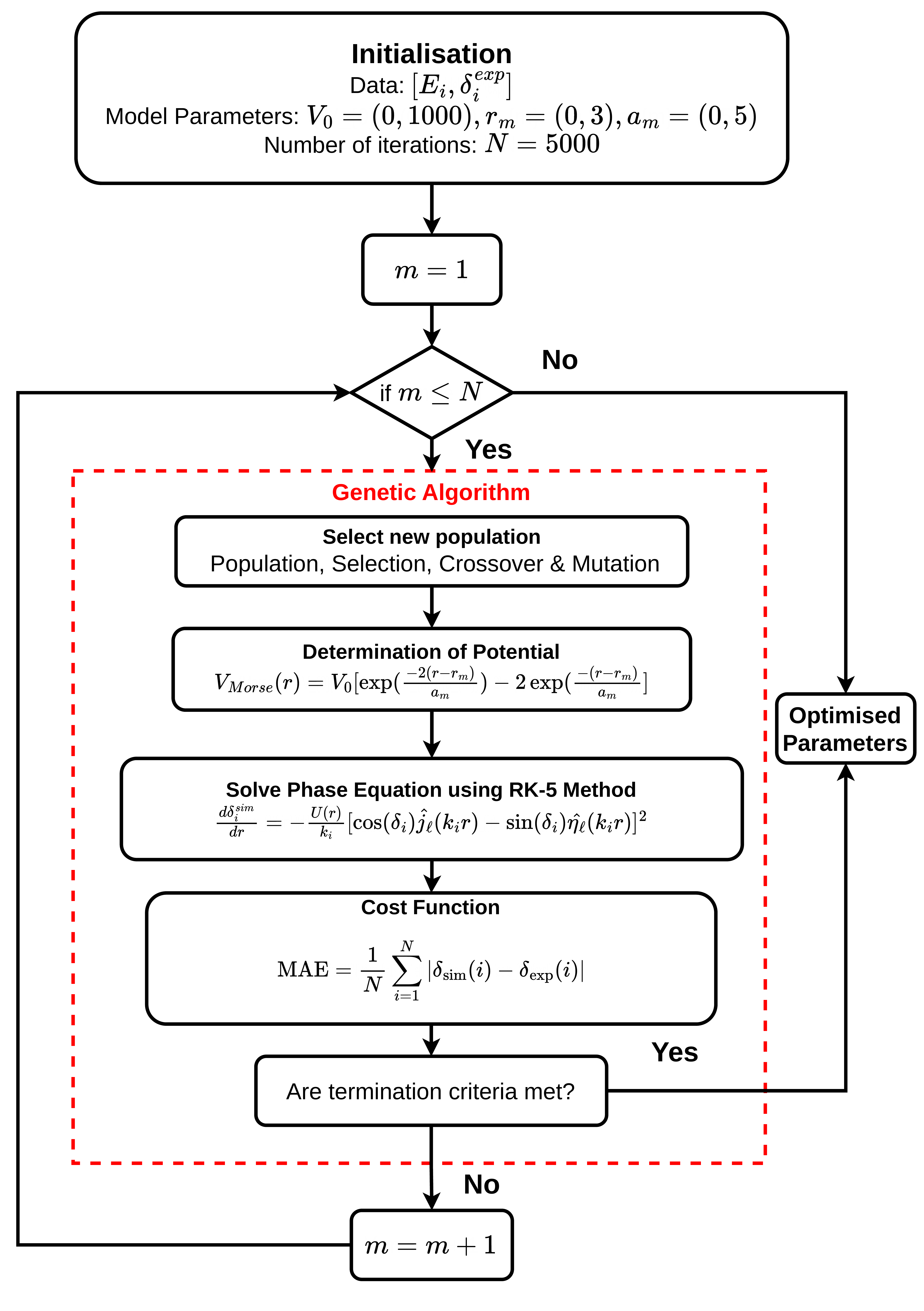}
\caption{Schematic representation of the Genetic Algorithm (GA) workflow employed for the optimization of the interaction potential parameters \cite{Arushi}.}
\label{fig:GA_flowchart}
\end{figure}

\noindent As shown in Fig.~\ref{fig:GA_flowchart}, the initial population ensures broad sampling of the parameter space. During the selection stage, candidate solutions with lower MAE values are preferentially retained. The crossover operator combines characteristics of high-quality solutions, whereas mutation introduces controlled variations that preserve population diversity and reduce the possibility of premature convergence. Through successive generations, the algorithm progressively converges toward an optimal set of interaction potential parameters.

\noindent Since the optimization procedure depends on randomly generated populations, independent runs may produce slightly different parameter values while achieving similar objective function values. To improve robustness and reproducibility, the optimization is repeated multiple times under identical parameter constraints, and the final reported parameters are obtained from their averaged values together with the associated uncertainties.

\noindent In the present analysis, all six reference phase-shift data points corresponding to laboratory energies $E_{\mathrm{lab}} = [1,\;3,\;4.5,\;6.5,\;10.5,\;19]~\mathrm{MeV}$ are included during optimization, and the total MAE is evaluated over the complete scattering dataset.

\subsection{Combinatorial Data Analysis (CDA)}
Combinatorial Data Analysis (CDA) is a non-genetic optimization approach that explores discrete parameter combinations instead of continuous parameter evolution. In this work, CDA is employed to determine the interaction parameters by systematically selecting subsets of reference scattering data and evaluating their ability to reproduce the complete phase-shift behavior.
The CDA methodology is based on the assumption that the number of reference data points used for parameter determination should correspond to the number of free parameters in the interaction model. Since the Morse interaction contains three adjustable parameters, namely $V_0$, $r_m$, and $a_m$, three reference phase-shift data points are initially selected for parameter estimation.
The fitting procedure can be represented as \{$E_1, E_2, E_3$...\} $\rightarrow$ \{$\delta_1(E_1), \delta_2(E_2), \delta_3(E_3)$...\}. The CDA procedure consists of the following steps:
\begin{enumerate}
\item \textbf{Selection of energy combinations}
The reference phase-shift dataset for the $nd$ system extends up to a laboratory energy of $19~\mathrm{MeV}$ and contains six energy values. Therefore, all possible combinations of three energies are generated, resulting in $^{6}C_{3} = 20$ possible combinations.

For each combination, the Morse potential parameters ($V_0$, $r_m$, and $a_m$) are varied freely and the corresponding scattering phase shifts are obtained by solving the phase function equation (PFE).
To identify suitable parameter sets, a selection criterion based on the Mean Absolute Error (MAE) is applied. Only parameter combinations satisfying the prescribed MAE threshold are retained for subsequent analysis.
\item \textbf{Parameter reduction and constrained optimization}
After identifying the retained three-parameter solutions, one parameter is fixed using the average value obtained from the selected combinations. In the present analysis, $r_m$ is fixed.
The remaining parameters, $V_0$ and $a_m$, are subsequently re-optimized using all possible two-energy combinations. For each combination, the PFE is solved again to obtain the simulated scattering phase shifts (SPS), and the corresponding overall MAE is evaluated.\footnote{Overall MAE refers to the fitting procedure in which a subset of energies is used for parameter estimation while the error is evaluated over the complete reference phase-shift dataset.} A second selection criterion is then applied to retain only those parameter sets that provide consistent agreement with the complete scattering dataset and preserve the corresponding bound-state properties.
\item \textbf{Final parameter estimation}
The final model parameters are obtained by averaging the retained solutions from the constrained optimization stage. The associated standard deviations are calculated to quantify the uncertainties in the extracted parameters. The resulting parameter distributions are subsequently used to construct the interaction potentials and evaluate the corresponding scattering observables. For validation, the final CDA-derived parameters are compared with those obtained independently using a Genetic Algorithm (GA)-based optimization under the same parameter constraints.
\end{enumerate}

\section{Results and Discussion}
\noindent The proposed framework combines Combinatorial Data Analysis (CDA) and a Genetic Algorithm (GA)-based optimization approach to construct nearly isospectral interaction potentials for the $^{2}S_{1/2}$ state of nucleon--deuteron ($nd$) scattering. The optimized potentials are evaluated through their ability to simultaneously reproduce the scattering phase shifts and the bound-state properties. This section presents the parameter extraction procedure using CDA, the statistical filtering strategy, the GA optimization behaviour, and the physical interpretation of the resulting interaction potentials.
\subsection{Combinatorial Filtering and Selection of the CDA Potential}

\noindent The Combinatorial Data Analysis (CDA) method was used to examine how the choice of scattering energies affects the optimized parameters of the effective Morse potential. Initially, all possible combinations of three energies selected from the six reference laboratory energies, $E_{\mathrm{lab}}=1, 3, 4.5, 6.5, 10.5,$ and $19~\mathrm{MeV}$, were considered. The total number of combinations is ${}^{6}C_{3}=20$. For each combination, the three Morse potential parameters, $V_0$, $r_m$, and $a_m$, were optimized by minimizing the MAE calculated at the selected energies. The resulting parameter sets were then evaluated using the complete reference phase-shift dataset to determine the overall MAE. The results are presented in Table~\ref{nd}.\\
\begin{table*}
\caption{Model parameters for 20 combinations obtained by minimising MAE, by considering three lab energies i.e $E_1$, $E_2$ and $E_3$. Overall MAE is calculated by considering all the data reference data points; $E_{\mathrm{lab}} =$ 1, 3, 4.5, 6.5, 10.5, and $19~\mathrm{MeV}$.}
\begin{center}
\begin{tabular}{l l r r l l l l l}
\hline \hline
Sr.No.&$E_1$ & $E_2$ & $E_3$ & $V_0$ & $r_m$ & $a_m$ & MAE & Overall\\
&(MeV) & (MeV) & (MeV) & (MeV) & (fm) & (fm) & (deg.) & MAE (deg.)\\
\hline
1 & 1 &  \ \  4.5  &  10.5 & 16.3009 & 1.8251 & 1.8153 & 7.0880 & 8.1182 \\
2 & 1 & \ \    6.5  &  19 & 16.0986 & 1.7617 & 1.8455 & 5.6882 & 8.1337 \\
3 &  1  & \ \  4.5  &  19 & 16.1187 & 1.7676 & 1.8425 & 4.9439 & 8.1286 \\
4 & 1 & \ \  10.5  &  19 & 16.0205 & 1.7391 & 1.8575 & 5.9428 & 8.1601 \\
5 & 1 & \ \  4.5  &  6.5 & 16.3349 & 1.8724 & 1.8104 & 6.7790 & 8.0553 \\
6 & 1 & \ \  3  &  6.5 & 16.0093 & 1.9167 & 1.8592 & 5.1164 & 7.6764 \\
7 & 1 & 3 &  \ \ 10.5   &  16.2341 & 1.8339 &  1.8252 & 5.4597 & 8.0281 \\
8 & 1 & 6.5 &  \ \  10.5  & 16.2668  & 1.8138 & 1.8204 & 7.8401 & 8.1146 \\
9 & 1 & 3 &  \ \  4.5  & 15.6362  & 1.9933 & 1.9193 & 4.2120 &  7.2385 \\
10 & 3 & 6.5 &  \ \  10.5  & 15.1223  & 1.8850 & 2.0099 & 6.4927 & 6.9184  \\
11 & 3  & 4.5 &  \ \  10.5  & 14.8708  & 1.9259 & 2.0581 & 5.5096 & 7.1187 \\
12 & 1 & 3 &  \ \ 19   & 16.0928  & 1.7600 & 1.8464 & 3.3236 & 8.1354 \\
13 & 3 &  \ \  4.5  & 6.5  & 14.5207 & 2.0451 & 2.1299 & 4.8583 & 7.6251 \\
14 & 3 &  \ \ 4.5   & 19  & 14.9320 &  1.8285 & 2.0461 & 3.5652 & 6.9547 \\
15 & 3 &  \ \  6.5  & 19  & 14.9353 & 1.8295 & 2.0455 & 4.5351 & 6.9536 \\
16 & 3 &  \ \    10.5 & 19  & 14.8583 & 1.8082 & 2.0606 & 5.0073 & 6.9814 \\
17  & 4.5 &  \ \  10.5  & 19  & 13.6627 & 2.0595 & 2.3336 & 4.2621 & 8.7084 \\
18 & 4.5 &  \ \  6.5  & 10.5  & 13.7968 & 2.1160 & 2.2988 & 4.9367 & 8.6856 \\
19 & 4.5 &  \ \  6.5  & 19  & 13.7099 & 2.0784 & 2.3212 & 3.3975 & 8.6923 \\
20  & 6.5 &  \ \  10.5  & 19  & 13.6352 & 2.0596 & 2.3409 & 5.5877 & 8.7992 \\             
\hline \hline
\end{tabular}
\end{center}
\label{nd}
\end{table*}

\noindent The selected-energy MAEs vary across the 20 combinations, demonstrating that the fitting accuracy depends on the particular subset of energies used in the optimization. The overall MAE, calculated using all six reference phase shifts, provides a common measure for comparing the resulting parameter sets. As shown in Table~\ref{nd}, the overall MAE ranges from $6.9184^\circ$ to $8.7992^\circ$. Thus, although the optimized parameters differ among the combinations, all 20 parameter sets exhibit overall MAEs below $10^\circ$. These results demonstrate that the selection of the energy subset influences the reconstructed potential and its agreement with the complete phase-shift dataset. However, the overall MAE alone is insufficient to establish the physical acceptability of a potential; its bound-state properties must also be examined.

\noindent A second-stage analysis was performed by fixing the Morse range parameter at $r_m=1.8960~\mathrm{fm}$ and optimizing the remaining parameters, $V_0$ and $a_m$, using pairs of reference energies. The six reference energies provide ${}^{6}C_{2}=15$ possible two-energy combinations. The corresponding optimized parameters and selected-energy MAEs are listed in Table~\ref{nd1}, together with the overall MAE calculated over the complete six-point dataset.

\begin{table*}
\caption{Model parameters for 15 combinations obtained by fixing $r_m=1.8960~\mathrm{fm}$. Each combination is determined using phase-shift data at two selected energies, $E_1$ and $E_2$. The column ``MAE'' gives the error for the selected energies, whereas ``Overall MAE'' represents the MAE calculated over the entire energy range. The average and standard deviation of parameters $V_0$ and $a_m$ are given at the bottom.}
\begin{center}
\begin{tabular}{l l l l l l l}
\hline \hline
Sr.No.&$E_1$ & $E_2$ & $V_0$ & $a_m$ & MAE & Overall\\
&(MeV) & (MeV) & (MeV) & (fm) & (deg.) & MAE (deg.)\\
\hline
1 & 1 &  \ \  10.5  & 15.7778 & 1.8960 & 6.4884 & 7.4768\\
2 & 1 & \ \    6.5  & 15.7778 & 1.8960 & 5.9318 & 7.4768\\
3 & 4.5 & \ \  6.5 & 15.7777 & 1.8960 & 7.7977 & 7.4767\\
4 & 4.5 & \ \  10.5  & 15.7777 & 1.8960 & 8.3544 & 7.4767\\
5 & 3 & \ \  10.5  & 15.7777 & 1.8960 & 5.9889 & 7.4767\\
6 & 3 & \ \  4.5  &  15.7777 & 1.8960 & 4.2688 & 7.4767\\
7 & 6.5 &  \ \ 10.5   & 15.7777 & 1.8960 & 9.5177 & 7.4767\\
8 & 1 &  \ \  3  & 15.7778 & 1.8960 & 2.4030 & 7.4768 \\
9 & 1 &  \ \  19 & 15.7778  & 1.8960 & 3.8389 & 7.4768 \\
10 & 3 &  \ \  19  & 15.7777 & 1.8960 & 3.3394 & 7.4767 \\
11 & 4.5 &  \ \ 19   & 15.7777 & 1.8960 & 5.7049 & 7.4767 \\
12 & 6.5 &  \ \ 19   & 15.7777 & 1.8960 & 6.8683 & 7.4767 \\
13 & 10.5 &  \ \  19  & 15.7777 & 1.8960 & 7.4249 & 7.4767 \\
14 & 3 &  \ \ 6.5 & 15.7777 & 1.8960 & 5.4322 & 7.4767 \\
15 & 1 &  \ \  4.5 & 15.7787 & 1.8960 & 4.7684 & 7.4768 \\ 
\hline
Average $\rightarrow$ & & \ \ & 15.7777 & 1.8960 &  5.8752 & 7.4767 \\
St.dev. $\rightarrow$ & & \ \ & ~0.0001 & 0.0001 & 1.9558 & 0.0001 \\
\hline \hline
\end{tabular}
\end{center}
\label{nd1}
\end{table*}

\noindent The results in Table~\ref{nd1} show that all 15 combinations yield nearly identical parameter values, with $V_0\approx15.7777~\mathrm{MeV}$ and $a_m\approx1.8960~\mathrm{fm}$. The overall MAE is approximately $7.4767^\circ$ for every combination. The selected-energy MAEs, in contrast, vary across the different pairs. This difference indicates that the quality of the fit at the selected energies depends on the chosen pair, even though the resulting overall fitting error remains nearly unchanged.

\noindent The near-identical parameter values and overall MAEs in Table~\ref{nd1} indicate that the two-energy optimization produces a highly stable numerical solution under the imposed parameter constraint. However, the table does not establish that only a subset of the 15 combinations satisfies an overall-MAE threshold of $8^\circ$, since all reported overall MAEs are approximately $7.4767^\circ$. Consequently, any further selection of candidate potentials must be based on an explicitly stated additional criterion, such as agreement with the required bound-state energy, rather than on the overall MAE alone.

\noindent The physical suitability of the candidate CDA interactions was further assessed through the bound-state properties of the effective two-body $nd$ system. The corresponding bound-state energies were calculated by numerically diagonalizing the Hamiltonian matrix using the matrix-mechanics approach described by Jugdutt and Marsiglio~\cite{Jugdutt2013}. A brief outline of the matrix-diagonalization method employed in this work is provided in \textbf{Appendix~B}. The calculated energies were then compared with the binding-energy of neutron--deuteron system to assess the consistency of the reconstructed interactions.

\noindent The numerical results demonstrate a rapid initial improvement in the fitting accuracy. The MAE decreases from $7.2176^\circ$ at $n=2$ to $7.0899^\circ$ at $n=5$ and further to $6.9204^\circ$ at $n=10$. This substantial early reduction indicates that the GA efficiently identifies improved regions of the parameter space during the initial stages of optimization. A small increase to $6.9212^\circ$ at $n=15$ is subsequently observed, illustrating that the objective function does not necessarily decrease monotonically at every iteration.

\noindent Beyond the initial stage, the improvement becomes progressively smaller. The MAE decreases to $6.9185^\circ$ at $n=20$ and $6.9183^\circ$ at $n=25$, followed by a gradual reduction to $6.9180^\circ$ at $n=40$. By iterations $50$--$55$, the MAE reaches approximately $6.9178^\circ$. The values obtained at $n=60, 70,$ and $78$ remain $6.9178^\circ$ to the reported precision. This behaviour indicates that the optimization has entered a near-converged regime, in which additional iterations produce negligible changes in the objective function.

\noindent The overall MAE decreases by approximately $0.2998^\circ$ between iterations $2$ and $78$, corresponding to a reduction of about $4.15\%$ relative to the initial value. Most of this improvement occurs during the first ten iterations, whereas the subsequent iterations primarily refine the solution and establish the stability of the fitting error. The observed plateau suggests that approximately $55$--$60$ iterations are sufficient to achieve the reported numerical convergence for the optimization run considered here.

\noindent It should be emphasized that convergence of the MAE does not, by itself, establish the uniqueness of the optimized interaction or guarantee that a global minimum has been reached. Similarly, stability of the objective function does not necessarily imply that all potential parameters or the entire potential profile have converged to a unique solution. The optimized Morse interaction is therefore treated as a candidate benchmark potential, whose suitability must be assessed through its reproduction of the reference scattering phase shifts and its consistency with the neutron--deuteron binding-energy constraint.

\noindent In summary, the GA optimization exhibits a clear two-stage pattern: a rapid initial reduction in the fitting error followed by a stable plateau. This behaviour provides a practical numerical criterion for terminating the optimization and selecting a candidate solution for further analysis. Together with the CDA results, the GA-based procedure provides an independent assessment of the effective Morse interaction and its ability to describe the neutron--deuteron scattering data within the adopted parametrization.
\subsubsection{Comparison Between CDA and the Genetic Algorithm}
\noindent The parameters obtained using the Genetic Algorithm (GA) are in close agreement with those extracted through Combinatorial Data Analysis (CDA), with the GA-derived parameters lying within the uncertainty range of the CDA results (Table~\ref{parameters}).\\
\begin{table}[ht]
\centering
\caption{Model parameters optimized using Combinatorial Data Analysis (CDA) and the Genetic Algorithm (GA), together with the corresponding mean absolute error (MAE), for the $^{2}S_{1/2}$ state of the $nd$ system. The last two columns list the analytical and numerical bound-state energies of the effective two-body $nd$ interaction.}

\label{parameters}

\begin{tabular}{cccccc}
\hline\hline
Analysis & $V_0$ (MeV) & $r_m$ (fm) & $a_m$ (fm) &
\multicolumn{2}{c}{B.E. (MeV)} \\
\cline{5-6}
& & & & Analytical & Numerical \\
\hline
CDA & $15.7777 \pm 0.0001$ & $1.8960$ &
$1.8960 \pm 0.0001$ &
$-6.25698^{+0.0001}_{-0.0004}$ &
$-5.491 \pm 0.0004$ \\

GA & $15.1657$ & $1.8903$ & $2.0019$ &
$-6.25701$ & $-5.3941$ \\
\hline\hline
\end{tabular}

\end{table}
\noindent The MAE values for CDA ($7.477\%$) and GA ($6.918\%$) are nearly identical, confirming comparable accuracy in reproducing scattering phase shifts. The close agreement between both optimization schemes demonstrates that the extracted interaction parameters are stable and not strongly dependent on the choice of optimization strategy.

\noindent It is noteworthy that the analytical binding energy of the effective two-body $nd$ interaction remains essentially conserved throughout the CDA and GA analysis and optimization processes. Furthermore, the consistency of the calculated analytical binding energies indicates the preservation of the bound-state energy estimate during potential reconstruction, supporting the ability of the optimized potentials to reproduce the scattering observables and bound-state properties of the system.
\subsection{Scattering Phase Shifts and Potential Band Structure}

\begin{figure}[!htbp]
\centering
~\includegraphics[scale=0.6,angle=360]{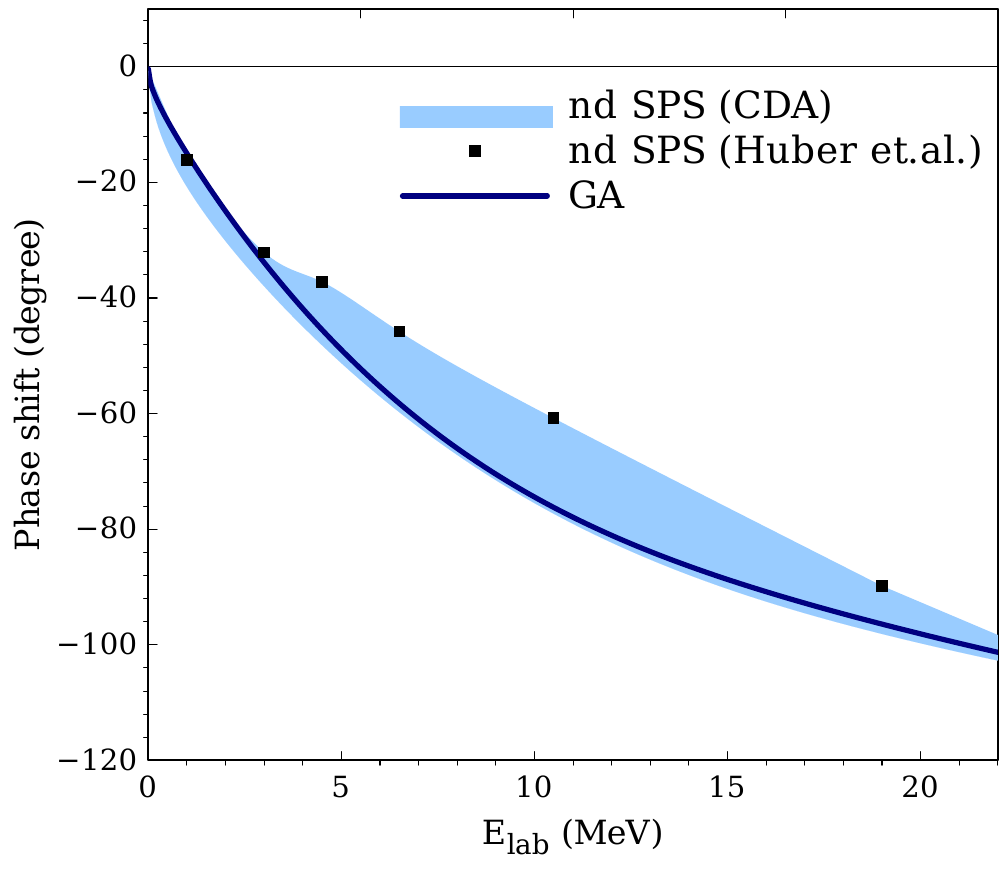}\\
~~~\includegraphics[scale=0.6,angle=360]{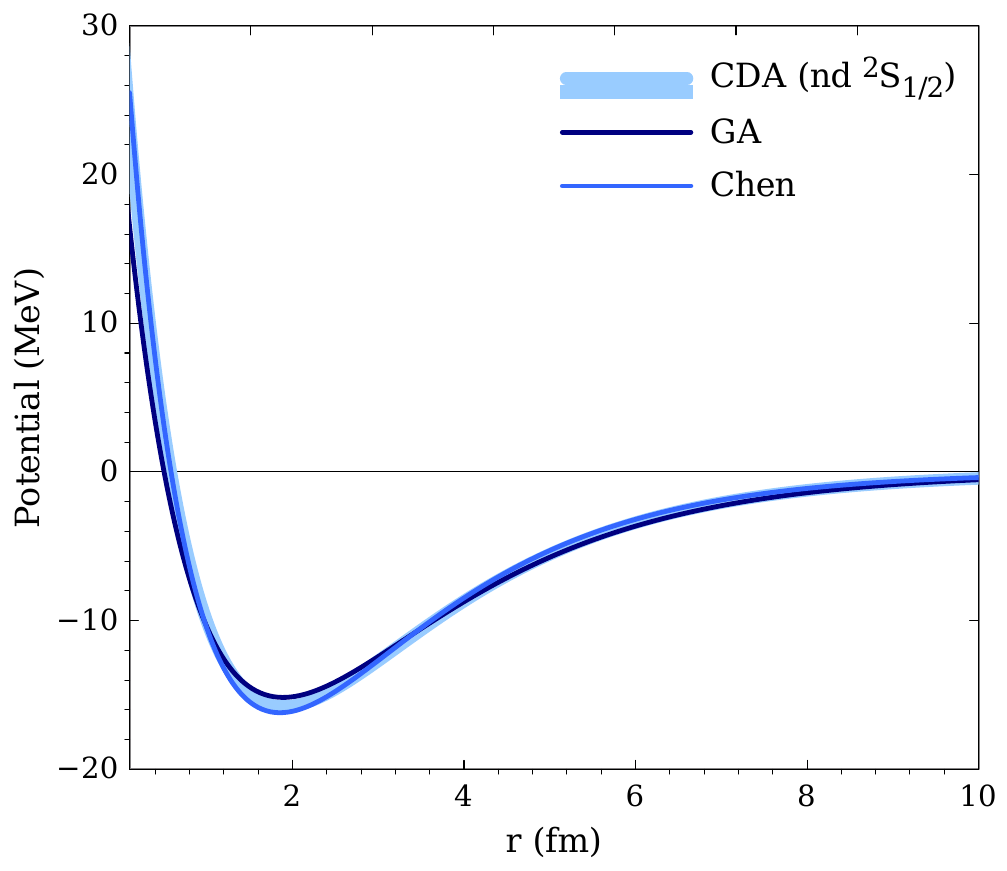}
\caption{Scattering phase shifts for the $nd$ system are shown in the upper panels, while the corresponding interaction potentials for the $nd\,{}^{2}S_{1/2}$ channel are presented in the lower panels. The shaded band represents the family of near-isospectral potentials obtained through Combinatorial Data Analysis (CDA), whereas the dark-blue solid line denotes the interaction potential obtained using Genetic Algorithm (GA) optimization. For comparison, the potential reconstructed using the Chen data \cite{Chen} is also included in the lower panels and lies within the CDA potential band. The close correspondence of the GA and Chen potentials with the CDA potential family further illustrates the consistency of these alternative potential reconstructions.}
\label{fig7}
\end{figure}

\noindent The interaction potentials and corresponding scattering phase shifts obtained from the present analysis are shown in Fig.~\ref{fig7}. The upper panels display the scattering phase shifts for the $nd$ system, while the lower panels show the corresponding interaction potentials for the
$nd ,{}^{2}S_{1/2}$ channel. The shaded band represents the family of isospectral potentials obtained through Combinatorial Data Analysis (CDA), arising from different admissible parameter combinations that satisfy the adopted MAE criterion. The relatively narrow width of the potential band indicates that the interaction is reasonably constrained by the available
scattering data. The resulting potentials exhibit the expected short-range attractive behavior of the effective $nd$ interaction in the $^{2}S_{1/2}$ channel.

\noindent A notable feature is that the interaction potential obtained using the Genetic Algorithm (GA) lies within the CDA potential band over the relevant radial range. This close correspondence demonstrates consistency between the two independent approaches and indicates that the principal
features of the extracted interaction are not strongly dependent on the optimization methodology. The finite width of the CDA band reflects the residual uncertainty associated with the determination of the potential parameters and illustrates the non-uniqueness of the inverse scattering problem, in which a family of nearly isospectral potentials can provide equivalent descriptions of the scattering data within the adopted numerical tolerance.

\noindent The corresponding scattering phase shifts reproduce the benchmark trend over the full energy interval from $1$ to $19~\mathrm{MeV}$, with only minor deviations at selected higher energies. A slight broadening of the phase-shift band at higher energies reflects the increased sensitivity of the scattering observables to variations in the interaction parameters; nevertheless, the overall agreement remains satisfactory across the investigated energy range.

\noindent The central outcome of this comparison is that the CDA procedure identifies a family of admissible interaction potentials rather than a unique potential solution, while the independently optimized GA potential falls within this CDA-derived family. The agreement between the two approaches therefore provides a stronger validation of the extracted interaction than the phase-shift error alone, demonstrating that the principal features of the potential are stable with respect to the choice of optimization methodology.
This consistency between the CDA-derived potential family and the independent GA solution provides evidence for the robustness of the inverse potential construction within the adopted numerical tolerance. The corresponding parameter sensitivity and optimization landscape are examined in the following subsection.
\subsection{Ground-state Wavefunction for the neutron–deuteron System}
The ground-state wavefunction for the neutron–deuteron ($nd$) system is obtained analytically using the Morse potential \cite{Matsumoto},
\[
V(r)=V_0\left[e^{-2(r-r_m)/a_m}-2e^{-(r-r_m)/a_m}\right],
\]
where \(V_0\), \(r_m\), and \(a_m\) denote the potential depth, equilibrium distance, and range parameter, respectively. Following the standard solution of the Morse-potential Schr$\ddot{\text{o}}$dinger equation, we introduce the dimensionless parameter
\[
a'=\sqrt{\frac{V_0~a_m^2}{\hbar^2/(2\mu)}},
\]
where \(\mu\) is the reduced mass of the neutron–deuteron system. The transformed coordinate is defined as
\[
z=2a'e^{-(r-r_m)/a_m}.
\]
For the ground state (\(n=0\)), the Morse wavefunction takes the form
\[
\phi_0(r)=N_0e^{-z/2}z^{b_0},
\qquad b_0=a'-\frac12,
\]
where the normalization constant is
\[
N_0=\left[\frac{(2a'-1)}{a_m~\Gamma(2a')}\right]^{1/2},
\]
and \(\Gamma\) denotes the gamma function. Using the parameters (see Table \ref{parameters}); \(V_0=15.166\) MeV, \(r_m=1.890\) fm, \(a_m=2.002\) fm, and \(\hbar^2/(2\mu)=31.1195\) MeV fm\(^2\), we obtain
\[
a'=1.39760269,\qquad b_0=0.89760269.
\]
Consequently, the ground-state wavefunction is
\[
\boxed{
\phi_0(r)=N_0
\exp\!\left[-\frac{z(r)}{2}\right]
[z(r)]^{0.89760269}
}
\]
with
\[
z(r)=2.79520538\,e^{-0.4995(r-1.890)}.
\]
The above expression gives the analytical ground-state solution associated with the Morse potential.
\begin{figure}[h]
\centering
~\includegraphics[scale=0.6,angle = 360]{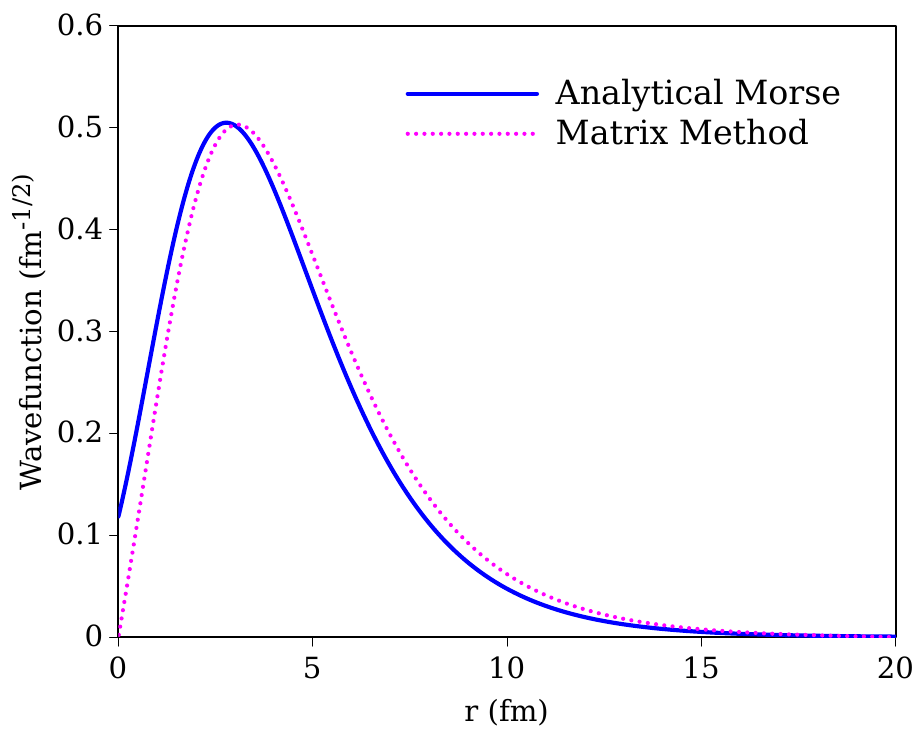}
\caption{Analytical neutron–deuteron wave function for the $^2S_{1/2}$ doublet state. The solid blue line represents the analytical Morse wave function, while the dotted line represents the results obtained using the numerical matrix method.}
\label{GS_wf} 
\end{figure}
\subsection{Phase shifts, Amplitude function and Wavefunction for $E > 0$}
\begin{figure}[h]
\centering
\includegraphics[scale=0.58,angle = 360]{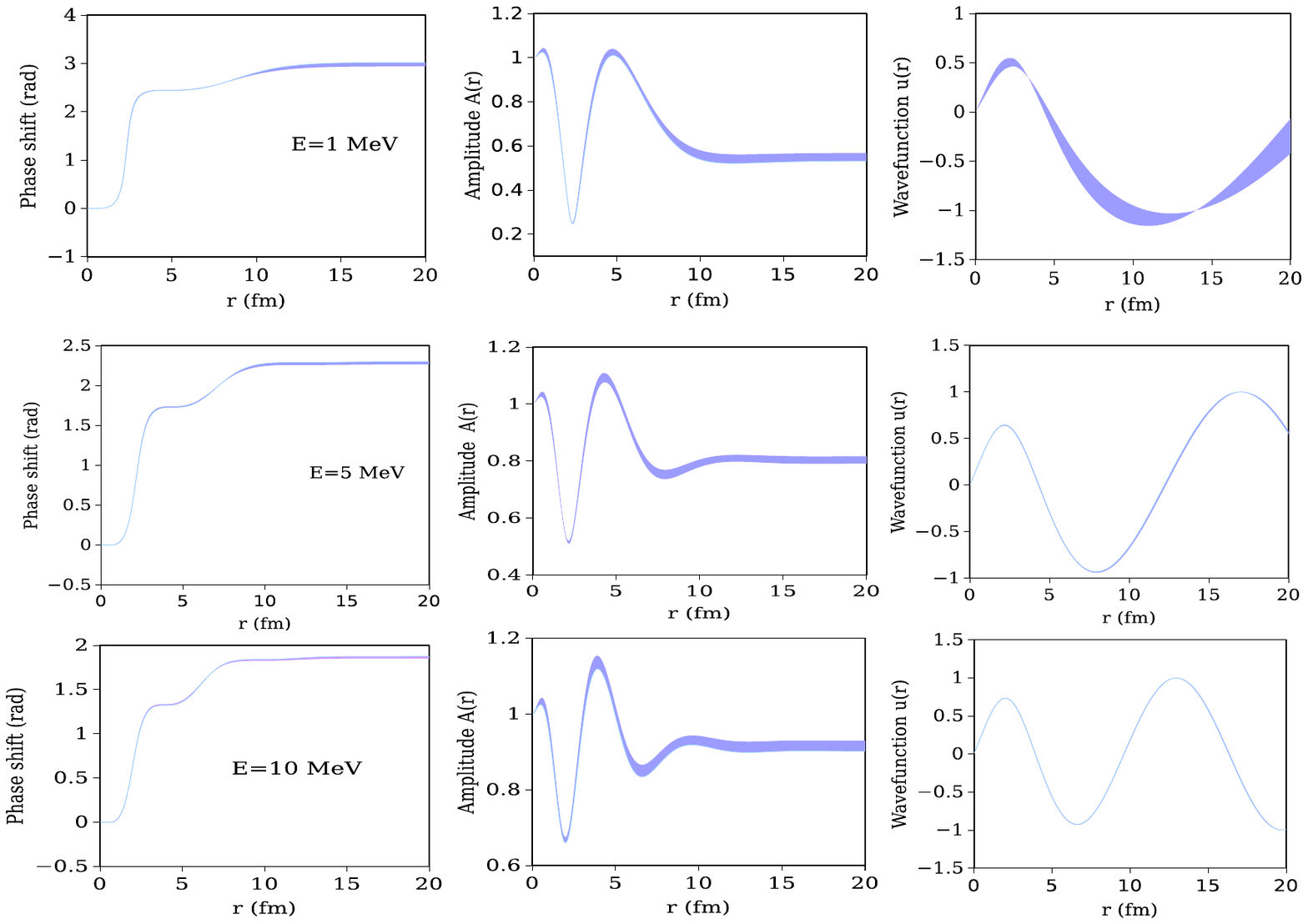}
\caption{Phase function $\delta_{0}(r)$, amplitude function $A_{0}(r)$, and radial wave functions $u_{0}(r)$ for the $^{2}S_{1/2}$ channel at $E_{\mathrm{lab}} = 1$, 5, and 10 MeV. The shaded bands represent the range of solutions obtained from Combinatorial Data Analysis (CDA), while the dashed curves correspond to the results obtained using the Genetic Algorithm (GA).}
\label{wave} 
\end{figure}

\noindent The behavior of the phase function $\delta_{0}(r)$, amplitude function $A_{0}(r)$, and the corresponding radial wave function $u_{0}(r)$ has been analyzed for the $^{2}S_{1/2}$ channel at laboratory energies $E_{\text{lab}} = 1$, $5$, and $10$ MeV, and is presented in Fig. \ref{wave}.\\
\noindent The phase function $\delta_{0}(r)$ exhibits a rapid variation in the short-range region, reflecting the strong influence of the interaction potential at small interparticle distances, and gradually approaches its asymptotic value as $r \rightarrow \infty$, corresponding to the physical scattering phase shift. The amplitude function $A_{0}(r)$ shows a smooth and monotonic behaviour, approaching a constant value asymptotically, thereby ensuring the proper normalization of the scattering wave function. The radial wave function $u_{0}(r)$ remains regular near the origin and exhibits the expected oscillatory behaviour at larger distances.

\noindent For all three laboratory energies, the shaded bands represent the family of solutions obtained using Combinatorial Data Analysis (CDA), reflecting the uncertainty associated with the extracted interaction parameters, whereas the dashed curves denote the corresponding results obtained using the Genetic Algorithm (GA). The close agreement of the GA curves with the CDA bands demonstrates that the independently optimized interaction reproduces the same scattering observables and remains well within the uncertainty range defined by the CDA analysis. This consistency confirms the robustness of the extracted interaction potential and the reliability of the proposed optimization framework.

\noindent Overall, the combined analysis of $\delta_{0}(r)$, $A_{0}(r)$, and $u_{0}(r)$ provides a consistent description of the scattering process, confirming the capability of the Phase Function Method to reproduce the physical observables for the $^{2}S_{1/2}$ partial wave at low energies.
\subsection{Low energy scattering parameters}

\noindent The effective-range approach provides a useful description of the low-energy behavior of neutron--deuteron ($nd$) scattering in the ${}^{2}S_{1/2}$ (doublet) channel. In the present work, the energy dependence of the doublet-channel phase shifts is analyzed using the modified effective-range approximation (ERA) proposed by Fukukawa et al. \cite{Fukukawa}. The effective-range function is expressed as
\begin{equation}
K(q_0)=\frac{-\dfrac{1}{a}+\dfrac{1}{2}r_e q_0^2}
{1+\left(\dfrac{q_0}{q_Q}\right)^2},
\label{eq:modified_ERA}
\end{equation}
\noindent where $K(q_0)=q_0\cot\delta_0(q_0)$ is the effective-range function, $q_0$ is the relative wave number of the neutron--deuteron system, and $\delta_0(q_0)$ is the $S$-wave phase shift in the doublet channel.\\
\begin{table}[h]
\caption{Scattering length ($a_{nd}$), effective range ($r_{nd}$),
and pole parameter ($q_Q$) for the $^{2}S_{1/2}$ state in
$nd$ scattering.}
\label{scat}
\begin{center}
\begin{tabular}{lcccc}
\hline\hline
Source & Model of interaction & $a_{nd}$ (fm) &
$r_{nd}$ (fm) & $q_Q$ (fm$^{-1}$) \\
\hline

\textbf{Present work (CDA)} & Morse &
$\mathbf{0.869 \pm 0.004}$ &
$\mathbf{-143.014 \pm 6.992}$ &
$\mathbf{0.060 \pm 0.001}$ \\

\textbf{Present work (GA)} & Morse &
$\mathbf{0.868}$ &
$\mathbf{-145.120}$ &
$\mathbf{0.059}$ \\

Reiner~\cite{reiner} & SW &
0.29 & --- & 0.045 \\

Fukukawa et al.~\cite{Fukukawa} & fss2 &
0.65 & -149.00 & --- \\

Chen et al.~\cite{Chen} & MT I--III &
0.71 & --- & --- \\

Kievsky et al.~\cite{Kievsky} & Av14 &
1.20 & --- & --- \\

Black et al.~\cite{Black} & Av18 + UR IXb &
0.63 & --- & --- \\

Experiment~\cite{Van} & Experimental &
0.65 & --- & --- \\
\hline\hline
\end{tabular}
\end{center}
\end{table}
\begin{figure}[h]
\centering
~\includegraphics[scale=0.6,angle = 360]{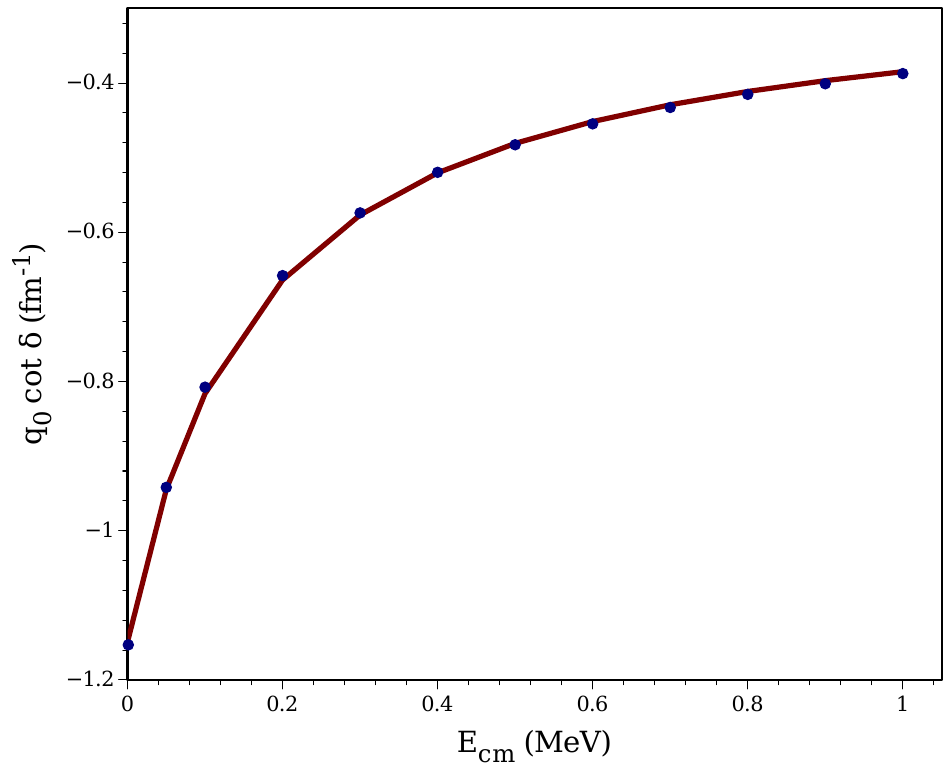}
\caption{Effective-range function $q_0\cot\delta_0(q_0)$ as a function of the center-of-mass energy $E_{\mathrm{cm}}$ for neutron--deuteron scattering in the ${}^{2}S_{1/2}$ (doublet) channel. The calculated values are compared with those obtained using the modified effective-range approximation (ERA).}
\label{ERA} 
\end{figure}
\noindent The parameters $a$ and $r_e$ denote the scattering length and effective range, respectively, while $q_Q$ is an additional parameter of the modified ERA. The scattering length and effective range are expressed in femtometres (fm), whereas $q_0$ and $q_Q$ are expressed in $\mathrm{fm}^{-1}$. Parameters $a$, $r_e$, and $q_Q$ were determined by fitting Eq.~(\ref{eq:modified_ERA}) to the low-energy phase-shift data in the ${}^{2}S_{1/2}$ (doublet) channel over the energy ranging between $E_{\mathrm{cm}}=0.001-1~\mathrm{MeV}$ \cite{Chen}. The resulting parameter values using CDA(GA) are reported in Table~\ref{scat}. The fitted value of the pole parameter, $q_Q=0.06 (0.059)~\mathrm{fm}^{-1}$, is reasonably close to the value of approximately $0.045~\mathrm{fm}^{-1}$ reported by Reiner \cite{reiner} in his study of the anomalous effective-range expansion for nucleon--deuteron scattering in the doublet
channel.\\
\noindent The quality of the fit was further examined by plotting the effective-range function $K(q_0)$ as a function of the center-of-mass energy $E_{\mathrm{cm}}$. Figure~\ref{ERA} compares the effective-range function calculated from the scattering phase shifts with that obtained using the fitted modified ERA. The agreement between the two sets of values indicates that the modified ERA provides a good description of the energy dependence of the effective-range function over the low-energy interval considered.
\section{Conclusion}

\noindent In this study, the inverse scattering problem for neutron--deuteron ($nd$) scattering in the ${}^{2}S_{1/2}$ (doublet) channel was investigated using the Phase Function Method (PFM) and an effective Morse-type interaction potential. Two complementary optimization approaches, Combinatorial Data Analysis (CDA) and the Genetic Algorithm (GA), were employed to determine the potential parameters from the benchmark phase shifts reported by Huber et al.~\cite{Huber} over the laboratory energy range of $1$--$19~\mathrm{MeV}$. The combined framework was used to examine the sensitivity of the reconstructed interaction to energy selection, assess optimization convergence, and investigate the associated bound-state and low-energy scattering properties.

\noindent The CDA analysis considered all ${}^{6}C_{3}=20$ combinations of three selected scattering energies. The overall mean absolute error (MAE), evaluated using all six reference phase shifts, ranged from $6.9184^\circ$ to $8.7992^\circ$. A complementary two-energy analysis was performed with the Morse parameter $r_m$ fixed, yielding nearly identical optimized parameters across the 15 combinations considered. The resulting CDA potential parameters were $V_0=15.778\pm0.0001~\mathrm{MeV}$, $r_m=1.896~\mathrm{fm}$, and $a_m=1.896\pm0.000~\mathrm{fm}$, as reported in Table~\ref{parameters}. These results illustrate the stability of the fitted parameters under the imposed constraints, although the reported uncertainties should be interpreted in accordance with the numerical precision and parameter-selection procedure.

\noindent The independent GA optimization yielded $V_0=15.166~\mathrm{MeV}$, $r_m=1.890~\mathrm{fm}$, and $a_m=2.002~\mathrm{fm}$. The convergence analysis showed that the MAE decreased from $7.2176^\circ$ at iteration $n=2$ to approximately $6.9178^\circ$ by iterations $55$--$60$, remaining unchanged to the reported precision through iteration $78$. The final GA error is comparable to the lowest overall MAE obtained in the three-energy CDA analysis. This agreement provides an independent numerical consistency check, while the differences in the optimized parameters indicate that comparable scattering fits can be obtained without requiring identical potential parameters.

\noindent The binding energy of the effective two-body $nd$ interaction remains essentially conserved throughout the CDA and GA analysis process, as reflected in the analytical values reported in Table~3. The analytical bound-state energies are $-6.25698^{+0.0001}_{-0.0004}~\mathrm{MeV}$ for CDA and $-6.25701~\mathrm{MeV}$ for GA, demonstrating the preservation of the binding-energy estimate across the two optimization approaches. The corresponding numerical energies obtained through matrix diagonalization are $-5.491~\mathrm{MeV}$ and $-5.394~\mathrm{MeV}$, respectively. Overall, the results indicate that the analytical binding energy is maintained throughout the reconstruction and optimization process using CDA and GA.

\noindent The low-energy scattering behaviour was further investigated using the modified effective-range approximation (ERA). For the CDA potential, the extracted scattering length, effective range, and pole parameter were $a_{nd}=0.869\pm0.004~\mathrm{fm}$, $r_{nd}=-143.014\pm6.992~\mathrm{fm}$, and $q_Q=0.060\pm0.001~\mathrm{fm}^{-1}$, respectively. The corresponding GA values were $a_{nd}=0.868~\mathrm{fm}$, $r_{nd}=-145.120~\mathrm{fm}$, and $q_Q=0.059~\mathrm{fm}^{-1}$. The close agreement between the two parameter sets demonstrates consistency between the CDA and GA descriptions of the low-energy scattering behaviour within the adopted effective interaction model. The extracted effective ranges are also comparable in magnitude to the value reported by Fukukawa et al.~\cite{Fukukawa}, whereas the calculated scattering lengths differ from several values listed in Table~\ref{scat}. These differences indicate that the reconstructed interaction does not reproduce all literature values identically and should be assessed in the context of the underlying interaction models and approximations.

\noindent An important outcome of this investigation is that the inverse reconstruction does not necessarily determine a unique Morse-type interaction. Different parameter combinations can reproduce the benchmark phase shifts with comparable errors, while additional constraints influence the resulting potential parameters and bound-state properties. The agreement between the CDA and GA low-energy parameters supports the numerical consistency of the two optimization approaches but does not establish uniqueness or guarantee that the effective interaction fully represents the underlying three-body dynamics.

\noindent Overall, the combined use of PFM, CDA, GA, and modified ERA provides a systematic computational framework for reconstructing and evaluating effective interactions for neutron--deuteron scattering. The study demonstrates the influence of energy selection and parameter constraints, the convergence of GA optimization, and the consistency of the extracted low-energy scattering parameters across the two methods. Further validation of the bound-state calculations, together with comparisons involving additional scattering observables and explicit three-body dynamics, is required to establish the broader physical applicability of the reconstructed Morse potentials.
\newpage
\appendix

\section{Appendix}

\subsection{Appendix A. Combinatorial Data Analysis Algorithm}

\begin{algorithm}[h!]
\caption{Combinatorial Data Analysis (CDA) for Inverse Potentials}
\begin{algorithmic}[1]

\Require Experimental/theoretical scattering phase shifts (SPS), Morse potential
parameters $(V_0,a_m,r_m)$, and corresponding energy values
\Ensure Final Morse potential parameters with uncertainties and
calculated scattering phase shifts

\State Initialize the Morse potential parameters $(V_0,a_m,r_m)$
\State Generate all possible combinations of the available energy
values and corresponding SPS data, ${}^{n}C_r$

\For{each combination in ${}^{n}C_r$}
    \State Solve the phase function equation using the RK-5 method
    \State Calculate the MAE between calculated and reference SPS
\EndFor

\State Store the parameter combinations and their corresponding MAE
values
\State Calculate the overall MAE using the complete scattering
phase-shift dataset

\State Select the combinations satisfying MAE $<10\%$
\State Determine $r_m$ by averaging the corresponding $r_m$ values
of the selected combinations
\State Fix $r_m$ to the obtained average value

\State Generate all possible two-energy combinations ${}^{n}C_2$
while keeping $r_m$ fixed

\For{each two-energy combination}
    \State Vary $V_0$ and $a_m$ and solve the phase function equation
using the RK-5 method
    \State Calculate the overall MAE using the complete scattering
phase-shift dataset
\EndFor

\State Retain the parameter combinations satisfying overall
MAE $<4\%$ and preserving the corresponding bound-state properties

\State Calculate the mean values and standard deviations of $V_0$
and $a_m$ from the retained combinations

\State Construct the final Morse interaction potential using the
averaged values of $V_0$, $a_m$, and the fixed $r_m$

\State Calculate the final scattering phase shifts and corresponding
interaction potential using the averaged parameters

\end{algorithmic}
\end{algorithm}

\subsection{Appendix B. Matrix Mechanics Formulation}

\noindent The bound-state energy associated with the effective
neutron--deuteron ($nd$) interaction obtained using the Phase
Function Method (PFM) is calculated by transforming the radial
Schrödinger equation into a matrix eigenvalue problem. For a
central potential, the reduced radial wave function $u(r)=rR(r)$
satisfies
\begin{equation}
-\frac{\hbar^2}{2\mu}\frac{d^2u(r)}{dr^2}
+\left[V(r)+\frac{\hbar^2\ell(\ell+1)}{2\mu r^2}\right]u(r)
=Eu(r),
\label{eq:radial_sch}
\end{equation}
where $\mu$ is the reduced mass and the Morse potential is
\begin{equation}
V(r)=V_0\left[
e^{-2(r-r_m)/a_m}-2e^{-(r-r_m)/a_m}
\right].
\label{eq:morse_matrix}
\end{equation}

\noindent The equation is solved in a spherical box of radius $a$, with
boundary conditions $u(0)=u(a)=0$. The radial wave function is
expanded in the orthonormal sine basis
\begin{equation}
\phi_n(r)=\sqrt{\frac{2}{a}}
\sin\left(\frac{n\pi r}{a}\right),
\qquad
u(r)=\sum_{n=1}^{n_{\max}}c_n\phi_n(r),
\label{eq:basis}
\end{equation}
whose kinetic-energy eigenvalues are
\begin{equation}
E_n^{(0)}=\frac{n^2\pi^2\hbar^2}{2\mu a^2}.
\end{equation}

Substitution into Eq.~(\ref{eq:radial_sch}) gives the matrix
eigenvalue equation
\begin{equation}
\sum_{m=1}^{n_{\max}}H_{nm}c_m=Ec_n,
\end{equation}
where
\begin{equation}
\begin{aligned}
H_{nm}={}&\delta_{nm}E_n^{(0)}\\
&+\frac{2}{a}\int_0^a
\sin\left(\frac{n\pi r}{a}\right)
\left[V(r)+\frac{\hbar^2\ell(\ell+1)}{2\mu r^2}\right]
\sin\left(\frac{m\pi r}{a}\right)\,dr.
\end{aligned}
\label{eq:hamiltonian}
\end{equation}

\noindent The Hamiltonian matrix is diagonalized numerically to obtain the energy eigenvalues and their corresponding eigenvectors. The lowest negative eigenvalue associated with a bound state is identified as the bound-state energy $E$, and the corresponding binding energy is given by $B=-E$. The numerical stability of the calculated energy is verified by increasing the box radius $a$ and the basis size $n_{\max}$ until convergence is achieved.\\ \\

\end{document}